\documentclass[sigconf]{acmart}

\usepackage{listings} 
\usepackage{xcolor}
\usepackage{mdframed} 
\usepackage{tikz}
\usepackage{longtable}
\usetikzlibrary{arrows.meta, positioning}
\usepackage{todonotes}
\definecolor{codered}{rgb}{0.6,0,0}
\definecolor{codegreen}{rgb}{0,0.6,0}
\definecolor{codegray}{rgb}{0.5,0.5,0.5}
\definecolor{codepurple}{rgb}{0.58,0,0.82}
\definecolor{backcolour}{rgb}{0.95,0.95,0.92}
\lstdefinestyle{mystyle}{
    backgroundcolor=\color{backcolour},   
    commentstyle=\color{codegreen},
    keywordstyle=\color{magenta},
    numberstyle=\tiny\color{codegray},
    stringstyle=\color{codepurple},
    basicstyle=\ttfamily\footnotesize,
    breakatwhitespace=false,         
    breaklines=true,                 
    captionpos=b,                    
    keepspaces=true,                 
    numbersep=5pt,                  
    showspaces=false,                
    showstringspaces=false,
    showtabs=false,                  
    tabsize=2
}
\usepackage{enumitem}
\usepackage{xcolor}
\usepackage{tikz}
\definecolor{customMagenta}{HTML}{E52CCF}

\usepackage{tabularx}   
\usepackage{booktabs}  
\usepackage[table]{xcolor} 
\usepackage{array} 
\AtBeginDocument{%
  \providecommand\BibTeX{{%
    \normalfont B\kern-0.45em{\scshape i\kern-0.25em b}\kern-0.8em\TeX}}}

\copyrightyear{2026}
\acmYear{2026}
\setcopyright{cc}
\setcctype{by}
\acmConference[ITiCSE ’26]{ACM Conference on Innovation and Technology in Computer Science Education}{July 13--15, 2026}{Glascow, Scottland}
\acmBooktitle{Proceedings of the ACM Conference on Innovation and Technology in Computer Science Education (ITiCSE ’26), July 13--15, 2026, Madrid, Spain}
\acmDOI{10.1145/nnnnnnn.nnnnnnn}  
\acmISBN{978-1-4503-XXXX-X/26/03}   

\setcopyright{none}
\renewcommand\footnotetextcopyrightpermission[1]{} 

\acmDOI{}
\acmISBN{}
\acmConference[]{}{}{}
\acmBooktitle{}

\begin{document}


\title[Individual Choices, Collective Consequences]{Individual Choices, Collective Consequences: \\Rethinking AI (Non)use, Agency, and Education Policy}

\author{Stephen MacNeil}
\affiliation{%
  \institution{Temple University}
  \city{Philadelphia}
  \state{PA}
  \country{US}}
\email{stephen.macneil@temple.edu	}
\orcid{0000-0003-2781-6619}

\renewcommand{\shortauthors}{Stephen MacNeil}

\begin{abstract}

Computing education research has largely focused on how individual students use AI and how it affects their learning. However, students learn together in shared educational environments where individual AI use can also impact others. Drawing on research on technology non-use, I propose a Model of Collective AI Use that acknowledges how AI use, and non-use, can vary across students. Individually, differences in AI use can lead students to develop different competencies during the same learning activities. Collectively, their use can change expectations of student productivity, how they interact with peers, and the learning environment itself. These changes can then influence how students subsequently use AI which creates a reciprocal relationship between individual use and the educational environment. For example, increasing the course pacing in response to AI use may pressure others to rely more heavily on AI than they would otherwise prefer. I argue that this can create an illusion of choice, even in classrooms where AI is optional. I use the model to reinterpret existing AI policies and propose a research agenda for advancing a collective understanding of AI practices in computing education.

\end{abstract}



\maketitle

\section{Introduction} 

The growing adoption of AI tools by computing students~\cite{hou2025evolving} has led educators to reconsider what students should learn, how they should learn it, and how their learning should be assessed~\cite{prather2023robots, prather2024beyond, porter2024learn}. Much of this work has framed around the individual student and helping them benefit from AI without becoming over-reliant on it or neglecting the fundamental skills~\cite{denny2024computing, prather2024widening, bernstein2025beyond}. However, AI use is not uniform~\cite{hou2024effects, alpizar2025students,smith2024early, prather2023robots, keuning2024students}, and individual students enrolled in the same course could vary in whether, when, and how they use AI. At the classroom level, this variation complicates course design when students take different paths to the same learning objectives.

Prior research on technology non-use provides a useful perspective for understanding how individuals engage with technology and the consequences of its use~\cite{satchell2009beyond, baumer2013limiting, boyd, skeba2021who, wyatt2003non}. This literature recognizes that use and non-use are not mutually exclusive, as individuals often change their use over time~\cite{baumer2013limiting}. Throughout this paper, I use the term \textit{AI Practices} to describe whether, when, and how individuals use or refrain from using AI. Research on non-use also shows how individuals can experience the consequences of a technology without using it themselves. For example, someone who opts out of social media may not be invited to events that are organized through those platforms~\cite{boyd, baumer2013limiting}. Although individuals may have control over their own technology practices, they have less control over how the practices of others impacts them.

Heterogeneous AI practices create problems for computing educators. Students may complete the same programming assignment while having substantially different learning experiences. For example, one student may implement a solution independently, while another using AI may gain experience specifying requirements and evaluating generated code. Both experiences can be valuable, but they can become problematic when students are intended to be working toward the same learning objectives.

While redesigning assignments for my visualization course, I realized that focusing on individual AI practices overlooks how those practices reshape the broader learning environment. For example, I considered making my assignments more difficult to challenge students using AI could simultaneously put unfair demands on students that do not use AI. Conversely, retaining existing assignments make the class less interesting for students using AI. I realized that I could not design for individual AI use in isolation because students’ collective habits were shaping my pedagogical choices, which could subsequently affect every student’s learning experience, even without a shift in formal policy. This shifted my perspective to think carefully about how collective student practices and the educational environment can shape each other.

Drawing on research on technology non-use~\cite{satchell2009beyond, baumer2013limiting, skeba2021who}, I propose a model that considers AI use from a collective rather than an individual perspective. This model considers how each individual student's AI practices and my own pedagogical decisions continuously shape one another, giving rise to uneven use and shaping the learning environment through individual and collective consequences. The consequences then reshape the conditions under which subsequent individual decisions are made. I use this model to examine the pedagogical challenges of uneven use, reconsider the merits and limitations of prohibitive, mandatory, and optional AI policies, and develop a research agenda informed by this collective perspective on AI use.

\section{Foundations and Motivation} 


\subsection{Technology Non/Use in HCI}

Research in human-computer interaction (HCI) originally focused on how people adopt and use technology. However, research on technology non-use challenged the assumption that adoption is a desirable or inevitable outcome~\cite{wyatt2003non, satchell2009beyond}. \citet{satchell2009beyond} moved beyond viewing non-use as an absence of use by arguing that it offers a meaningful way to study and understand technology. When individuals decide not to use technology, it can reveal things about their underlying values, beliefs, or constraints. 

Research on non-use has also evolved to understand technology use as spectrum rather than as stable or binary practices. In a study of Facebook, \citet{baumer2013limiting} discovered how individuals often transitioned between adopting, limiting, discontinuing, and resuming their use of Facebook. The terms (non)use and non/use were introduced to convey the false dichotomy between use and non-use. Decisions about technology use are also influenced by social pressures, such as the need to stay in touch with friends, access information, or participate in social events~\cite{boyd}, and these pressures often emerge over time. For example, \citet{mazmanian2013autonomy} studied mobile email use and showed how access initially gave workers more flexibility and autonomy, but eventually, expectations of availability emerged that made it harder to disconnect from work. They referred to this phenomenon as the \textit{autonomy paradox}. Consequently, autonomy can be constrained by the social practices that result from technology use. \citet{skeba2021who} studied whether individuals perceived their engagement with technology to be voluntary. They found that perceived agency was impacted by personal characteristics, including their education level. These studies suggest that how people engage with technology is a complex process mediated by social and structural factors.

\subsection{AI Non/Use in Computing Education}

Computing education researchers are beginning to engage with similar questions with researchers starting to challenge the necessity and inevitability of AI adoption~\cite{keuning2026reconsidering, campbell2026double, padiyath2024do}. These challenges are motivated in part by the growing empirical evidence of harms associated with AI use~\cite{bernstein2025beyond, prather2024widening, hou2025all, hamilton2026stuck, mak2026navigating, denny2024computing}. Critiques included \citet{keuning2026reconsidering} questioning the urgency of integrating AI into computing courses, while \citet{campbell2026double} raised equity concerns about AI adoption in computing education.

In addition to studies of students' AI practices~\cite{hou2024effects, zastudil2023generative, alpizar2025students,smith2024early, prather2023robots, keuning2024students}, computing education researchers have also  documented students' motivations for limiting or avoiding AI, including concerns about learning independently~\cite{haindl2024students, prather2023robots, derya2026from, ramirez2025understanding, lepp2025does}, enjoyment of programming~\cite{haindl2024students, prather2023robots, derya2026from, lepp2025does}, concerns about hallucinations~\cite{haindl2024students, derya2026from, ramirez2025understanding}, and ethical objections~\cite{lindkvist2026choosing, hamilton2026stuck, prather2023robots, derya2026from}. Concerns about AI use can coexist with continued use~\cite{hamilton2026stuck} and across these studies, only a small minority of students report never using AI.


However, students do not make decisions about their AI use in isolation. Drawing on social shaping theory, \citet{padiyath2024insights} demonstrated that students' AI use was informed by perceptions of peer use. Two recent studies also show how AI adoption can impact peer interactions and learning communities, including instances in which students seeking help from their peers were redirected to AI~\cite{hou2025all, hamilton2026stuck}. Whereas the former shows how perception of others influences individual adoption, the latter shows how peers' collective adoption can have a big impact on a student's learning experience regardless of that student's own AI use.

In challenging technological determinism, \citet{padiyath2024do} encouraged students to exercise their agency in determining the role of AI in their education. In subsequent work, they introduced personal contracts to help students establish, reflect on, and adapt their AI practices, and found that even students who valued their contracts struggled to adhere to them under social and academic pressure~\cite{padiyath2026self}. While these findings highlight the challenges of individual self-regulation, they also raise broader questions about the conditions under which students exercise agency. Research on technology non-use suggests that technology adoption can lead to conditions that make non-use increasingly difficult~\cite{boyd, baumer2013limiting, mazmanian2013autonomy}. In shared educational environments, students' individual AI practices may collectively reshape the conditions under which they and their peers make subsequent decisions about AI use. This can create an \textit{illusion of choice}, where students retain the ability to make choices even as their preferred practices become less viable.

\subsection{My Experience Redesigning My Class}

The model proposed in this paper was motivated in part by my recent experience redesigning an undergraduate visualization course. Students use D3 but they often struggle with the declarative and functional aspects. Many of my students also require remedial support with JavaScript and web development. I usually provide a fair amount of scaffolding to help students be successful.

I have always allowed my students to use AI because I believe they should have agency over how they learn, but as students began completing assignments more quickly and producing more polished projects, my expectations of what students could accomplish began to change. As I redesigned the course, I considered increasing the assignment difficulty and the course pacing to keep things interesting and incorporate more opportunities for open-ended data analysis. However, I realized that my changes were motivated by an implicit assumption of AI use. Students' individual AI practices were collectively influencing my pedagogical decisions and, more subtly, my expectations for students' work. These changes could affect the learning experiences of all students and potentially influence their subsequent decisions about whether to use AI, and these shifts were happening without any changes to my AI policy.

This experience challenged me to reconsider how I thought about student agency. Even students who carefully considered their learning goals and established boundaries for their AI use would have little control over how my pedagogical decisions might affect their ability to maintain those boundaries. Although I had not changed my AI policy, I was considering changes to my course that could make certain choices more difficult for students.

\begin{figure}
    \centering
    \includegraphics[width=\linewidth]{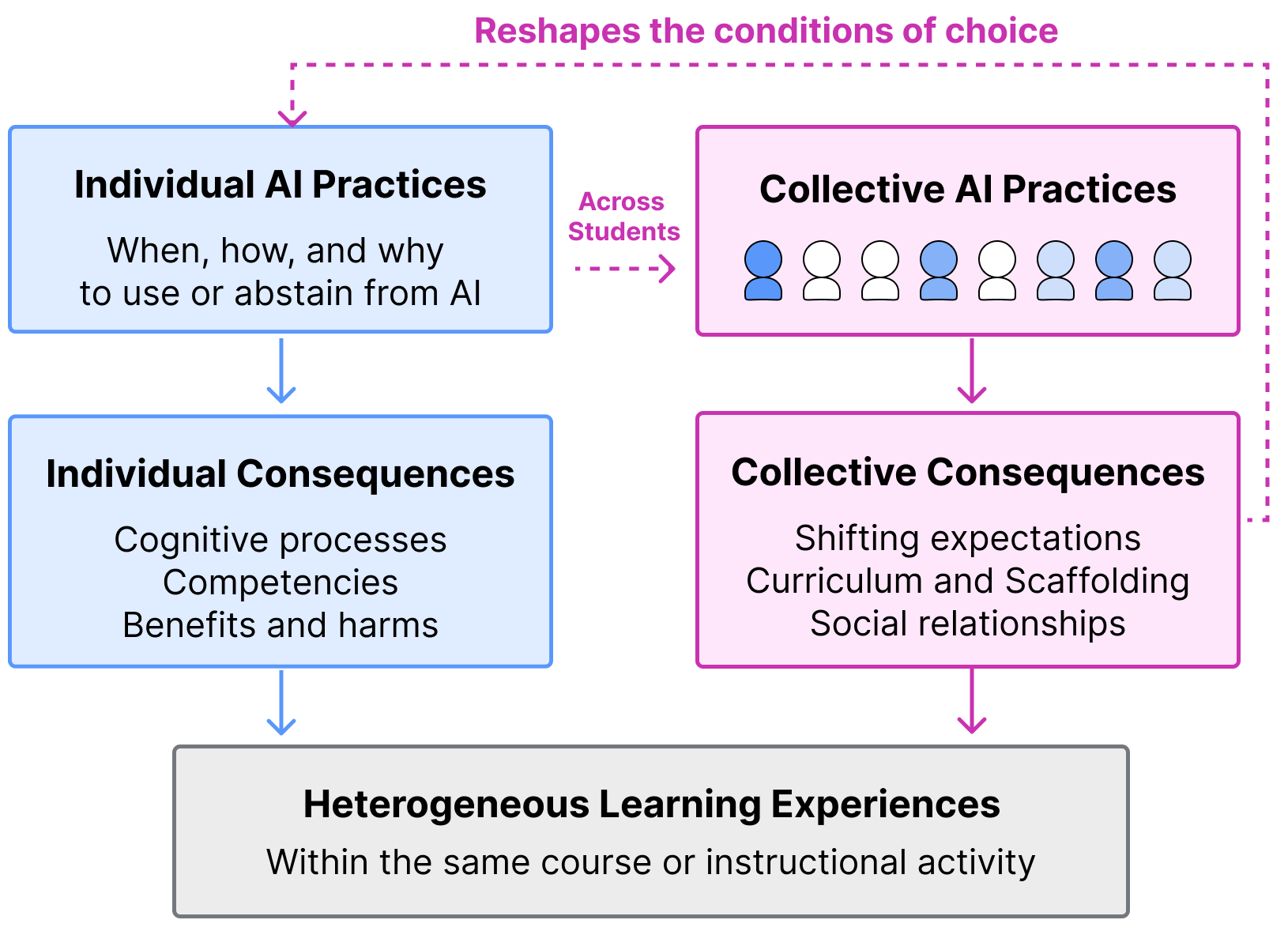}
    \caption{Individual decisions about AI lead to individual and collective consequences, which can reshape the learning environment and impact individuals' decisions.}
    \label{fig:model}
\end{figure}

\section{A Model of Collective AI Use}


Previous research in computing education has primarily focused on individual students' AI practices and how these practices affect their learning. However, students learn within shared educational environments that are collectively shaped by their own and others' AI practices. As these environments change, students' learning experiences and the conditions under which they make subsequent decisions about AI use also change. Drawing on research on technology non-use, I propose a Model of Collective AI Use  (Figure~\ref{fig:model}).

The model distinguishes between two pathways through which students' decisions about AI use shape the learning environment. First, differences in students' own AI practices can lead to different learning opportunities, benefits, and harms. Second, individual AI practices collectively actually shape the learning environment itself which can introduce consequences that students may experience regardless of their own AI practices.

Finally, the model also considers how the collective consequences of AI use influence students' subsequent decisions about their use. This feedback loop captures how students' AI practices and their learning environments continually reshape each other over time.

\begin{table*}[t]
    \centering
    \caption{Illustrative variations in students' practices of AI use 
    and non-use and their potential implications for individual 
    learning opportunities and outcomes.}
    \label{tab:individual-consequences}
    \begin{tabularx}{\textwidth}{lll}
        \toprule
        \textbf{Dimension} &
        \textbf{Contrasting AI Practices} &
        \textbf{Potential Learning Opportunities} \\
        \midrule

        Problem Formulation &
        Develop a plan vs. evaluate generated plan &
        Requirements analysis, solution design, and evaluation \\
        \addlinespace

        Implementation &
        Write code vs. generate and modify code  &
        Code implementation, comprehension, and evaluation \\
        \addlinespace

        Debugging &
        Investigate errors vs. evaluate suggested fixes  &
        Debugging strategies and skills \\
        \addlinespace

        Metacognition &
        Delegate familiar vs. unfamiliar tasks &
        Self-monitoring, reflection, and evaluation of feedback \\
        \addlinespace

        Help-seeking &
        Consult peers or instructors vs. AI &
        Question formulation, and collaboration \\
        
        \bottomrule
    \end{tabularx}
\end{table*}

\subsection{Divergent Individual Consequences}

Prior research on the impacts of AI, including benefits and harms, has focused primarily on students as individuals~\cite{prather2023robots, prather2024beyond, bernstein2025beyond}. Taking a collective perspective, I consider what happens when students in the same class engage in different AI practices. Even for the same activity, divergent AI practices can lead to very different learning experiences and cognitive tasks. While these differences can be beneficial, they become problematic if students are expected to achieve the same learning objectives.

\subsubsection{Individual AI Practices}

Students differ considerably in when, how, and for what purposes they use AI~\cite{hou2024effects, alpizar2025students, smith2024early, prather2023robots, keuning2024students}. Even within a single learning activity, students make numerous decisions about which tasks to delegate to AI and which to complete themselves. For example, a student may choose not to use AI for the parts of an assignment that they enjoy or that they believe are important to learn, while delegating other aspects to AI. What students prioritize as enjoyable or valuable may vary widely, and their priorities may also depend on their ability to use AI or the competing workload from their other classes. 

Instructors may anticipate these differences and provide careful scaffolding and guardrails to constrain AI practices; however, in my experience, instructors often fail to anticipate how students will use AI. For example, an instructor told me that they let their students use AI and expected that they would use Github Copilot and ChatGPT to help write code and provide personalized explanations. They were surprised to discover that students could complete entire assignments using agentic coding tools by simply providing the assignment brief. Therefore, even when instructors have a particular AI practice in mind, students may approach the activity differently.

\subsubsection{Divergent Learning Experiences}

These variations are consequential because what students learn from an assignment depends on how they complete it. For example, one student may use AI to generate code and then debug it independently, while another may write code independently but rely on AI when they encounter an error message that they do not understand. Although both students produce working code, they are engaging in very different cognitive tasks and developing separate competencies. Both approaches can be valuable but they offer different learning opportunities. Table~\ref{tab:individual-consequences} shows how variations in AI practices may afford students different opportunities to develop competencies. 

Students may also allocate their effort differently across an assignment. Some students may spend hours working through a problem that they could solve in minutes with AI because they want to understand it better. Others may use AI to spend less time on parts of an assignment that they feel offers little learning value. However, decisions about what provides learning value may differ across students. Finally, differences in AI practices may also change the benefits and harms experienced by each student~\cite{bernstein2025beyond}.

While diverse learning experiences are valuable, most courses are organized around shared learning objectives, instructional activities designed to support those objectives, and assessments intended to establish that they are attained. Students may produce comparable deliverables despite developing different competencies. These differences could accumulate across assignments and present challenges in subsequent courses that rely on those competencies as prerequisite courses.

\subsubsection{Interactions with Existing Educational Inequities}

Students can even experience different consequences when engaging in the same AI practices. For example, consider two students with different levels of programming expertise that engage in the same AI practice, such as generating code, but they differ in their ability to understand, evaluate, or learn from that code. Consequently, the benefits and harms associated with AI practices may also depend on the competencies that students have already developed.

Students already enter the classroom with varying levels of preparedness, prior experience, and access to resources~\cite{margolis2010stuck, wang2017diversity, bui2023prior}. These differences, which sometimes contribute to disparities in performance, may be exacerbated by specific AI practices. For example, recent empirical work by \citet{prather2024widening} showed how less prepared students had worse outcomes when using AI.

\subsection{Collective Consequences}

Collective consequences emerge when individual AI practices impact the environment in which others learn. These consequences are not necessarily experienced uniformly, nor are they limited to students who use AI. They may emerge through changes in students' practices, instructors' pedagogical decisions, or shared educational expectations. I identify four ways in which these consequences may manifest within computing classrooms.

\subsubsection{Productivity and performance norms} 

As students use AI to complete assignments more quickly or produce more impressive artifacts, instructors may begin to expect more from their students and increase the complexity of their assignments. Even when the assignments and grading criteria remain the same, students or instructors may implicitly recalibrate their expectations. Students who would otherwise prefer to complete coursework independently may begin to feel pressure to use AI to remain competitive. Similarly, students who already use AI may feel pressure to use it more. These pressures align with prior research on how technology adoption can increase the perceived costs of non-use~\cite{baumer2013limiting, boyd}.

\subsubsection{Assessment and grading}

In addition to shaping expectations about students' own performance, collective AI use may also influence how instructors evaluate performance. As instructors encounter increasingly impressive student submissions, their expectations may change, either explicitly through revisions to assessment criteria or implicitly through judgments about the quality of student work. These changes may reflect the capabilities of AI-assisted workflows rather than the competencies students are developing. Students who are great at writing code without AI may produce relatively modest artifacts, while students producing sophisticated artifacts with AI may have fewer opportunities to develop fundamental skills. This raises questions about whether grades remain fair and what those grades represent.

\subsubsection{Curriculum and instructional scaffolding}

Some instructors may adapt their classes to take advantage of the new learning opportunities that AI provides or to address the challenges it introduces. For example, instructors may redesign assignments to ensure that AI-assisted work still requires meaningful cognitive engagement. Alternatively, they may assign larger or more complex projects, expecting AI to speed up routine work so students stay engaged. Instructors may also reconsider which competencies to prioritize, how much scaffolding students need, or what students can accomplish within a semester. Although these changes may be reasonable, their implications are not necessarily the same for students with different AI practices. For example, students who limit their AI use may need to work much harder just to keep up.

\subsubsection{Social relationships and learning communities} 

There is growing empirical evidence that collective AI use is impacting how students seek help, collaborate, and perceive each other~\cite{hou2025all, hou2024effects, hamilton2026stuck, padiyath2024insights}. For example, \citet{hou2025all} showed how AI use can displace social support from peers. \citet{hamilton2026stuck} showed instances where students judged their peers' use of AI and concealed their own use. Collective AI use can therefore impact how students access information and access to social support. In collaborative assignments, students may also feel conflicted when their preferred AI practices differ from those of their teammates. Students may feel pressured to rely more heavily on AI than they would prefer or have their competence questioned for using it too much.

\begin{table*}[t]
    \centering
    \caption{Limitations of common classroom AI policies when 
    examined through the lens of technology non-use.}
    \label{tab:ai-policies}
    \begin{tabularx}{\textwidth}{lll}
        \toprule
        \textbf{AI Policy} & \textbf{Implicit Assumption} 
        & \textbf{Limitation} \\
        \midrule

        Prohibited &
        Prohibiting AI establishes non-use. &
        AI use may continue, and enforcement introduces challenges and inequities. \\
     
        \addlinespace

        Mandatory &
        Prescribing AI establishes uniform use. &
        Students may use AI in unintended ways or circumvent guardrails. \\
        \addlinespace

        Optional &
        Permitting choice preserves agency. &
        Collective adoption may undermine the viability of students' choices. \\

        \bottomrule
    \end{tabularx}
\end{table*}

\subsection{Revisiting AI Policies}

The previous sections illustrate how collective AI use can lead to divergent learning experiences and collective consequences that undermine meaningful choice. One reasonable response to these challenges might be to remove choice by either prohibiting or requiring AI use. However, neither approach removes the underlying variability in how students use AI. Prohibiting AI does not guarantee non-use, and requiring use does not guarantee that students use AI as prescribed. Students may still use AI in ways that instructors did not intend or anticipate. Viewed through the lens of technology non-use, these policies may mitigate certain pedagogical and ethical concerns while introducing or exacerbating others. In the following sections, I examine the limitations of three popular approaches to governing AI use when examined through the lens of technology non-use. An overview of these limitations is summarized in Table~\ref{tab:ai-policies}.

\subsubsection{Prohibited AI Use}

Prohibiting AI may appear to preserve opportunities for students to independently develop fundamental skills. However, prohibiting AI does not guarantee non-use, nor does it protect students from the consequences of others' use. Students who follow the policy may be disadvantaged by peers who circumvent it. Furthermore, enforcing prohibition may disproportionately affect students whose use is more easily detected. If AI use is harder to detect when students use more expensive tools, students who can afford those tools may be less likely to face penalties.

More fundamentally, AI detection will likely remain an arms race with increasingly sophisticated detection and enforcement methods competing against new models. Prohibitive policies also establish an adversarial relationship between students and instructors which can lead to resentment when instructors use AI for teaching. \citet{hamilton2026stuck} showed how moralizing AI use may also exacerbate shame and concealment. Prohibiting AI may simply change the visibility of AI use without resolving the collective consequences of it. 

Finally, while prohibiting AI may encourage students to develop fundamentals in introductory courses, it may feel disingenuous to students in upper-level courses given the widespread industry expectations that students have experience using AI.

\subsubsection{Mandatory AI Use}

Requiring AI use also appears to be an attractive option because instructors could attempt to standardize AI practices across students. Instructors can design learning activities, provide instructional scaffolding, and establish assessment expectations around shared assumptions about students' use of AI. This may mitigate some disparities associated with mixed use, especially when instructors also ensure equitable access to AI tools.

However, standardizing AI practices is easier said than done. Even well-specified activities leave ambiguity about how AI can be used both within and outside of those activities. While guardrails and scaffolding can help to constrain use~\cite{denny2024desirable, liffiton2024codehelp, kazemitabaar2024codeaid}, students often find ways to work around them~\cite{kapoor2025exploring, eastwood2026guardrails}. In addition, students may appropriate AI in ways that instructors did not intend or anticipate~\cite{dourish2023appropriation}.  Finally, if developing judgment about AI use is itself a learning objective~\cite{padiyath2026self}, prescribing every decision about AI use may undermine that objective.

Requiring AI use also raises ethical considerations. Students may have legitimate concerns about environmental impacts, implications for labor, reproduction of societal inequities, or consequences for their own learning~\cite{keuning2026reconsidering, campbell2026double, mak2026navigating}. The students who are concerned about the impacts of AI on their careers~\cite{hamilton2026stuck} may be uncomfortable with being required to use technologies they perceived as a threat to their futures~\cite{hamilton2026stuck}. Requiring AI use may make students feel like they are acting against their own values. 


\subsubsection{Optional AI Use}

Although making AI optional mitigates some of the ethical and pedagogical challenges associated with prohibiting or requiring AI, it does not necessarily preserve student agency. Approaches such as personal contracts~\cite{padiyath2026self} can help students to reflect on their learning goals and make more deliberate decisions about their AI practices. However, even if students established preferred practices and adhere to them, they may still be disadvantaged by others' AI use. Subsequent changes in their AI practices may not reflect changes preferences have changed or a break down in their self-regulation. They may just be adapting to the realities of a learning environment shaped by collective AI use.

This distinction is particularly important given findings by \citet{hamilton2026stuck} that students experienced shame and guilt when their AI practices conflicted with their values, yet continued to use AI. Emphasizing individual self-regulation without acknowledging these collective pressures may inadvertently encourage students to blame themselves for circumstances over which they have limited control~\cite{hou2025all, hamilton2026stuck}. Personal contracts could be adapted to help students recognize these pressures, reflect on how they influence their decisions, and navigate the resulting trade-offs. 

Perhaps the biggest practical challenge is the amount of ongoing work all of this entails. Students would need to reflect on their own evolving AI practices while also considering their peers' AI use, and changes in how their courses are taught. They would need to do so across multiple courses, while instructors simultaneously figure out how adapt their teaching in response to collective AI use. The cumulative time and effort this demands of both students and instructors is itself a potential consequence of collective AI use.


\subsection{Implications of a Collective Perspective}

The Model of Collective AI Use broadens our research focus to aspects of AI use that are difficult to account for from an individual perspective. Learning communities, instructional practices, and curricula may all be affected by collective AI use. Understanding the nature and extent of these changes represents an important direction for computing education research.

This perspective also challenges the idea that student agency can be understood solely in terms of individual choice. Supporting agency requires more than developing students' capacity to make informed decisions or simply giving them permission to use AI. Educators must attend to the conditions under which students make their decisions. Similarly, AI policies cannot be evaluated solely by what they permit or restrict. Policies should also be evaluated by the educational environments that emerge when they are applied.

The educational environment and students' agency over their AI practices can also change over time. As AI practices and instructional practices evolve, a policy that once supported meaningful choice may no longer do so, even if the AI policy has not changed. Student agency is a moving target that requires an ongoing awareness of the collective consequences of AI use.

\section{A Research Agenda for Collective AI Use}

The implications of a collective perspective extend beyond AI policy and student agency. By focusing primarily on students' individual interactions with AI, we risk overlooking phenomena that only become apparent when we consider the classroom as a collective. I propose six research directions for advancing this broader understanding of AI in computing education.

\begin{itemize} 
\item \textbf{Characterizing AI practices.} 

Although prior research has documented variation in students' AI practices, less attention has been paid to what happens when these practices coexist within the same classroom. A collective perspective shifts the focus from characterizing individual AI practices to understanding their distribution within a classroom. \textit{What AI practices coexist within a single classroom, and how do these patterns evolve across instructional activities and over time?}

\item \textbf{Examining divergent learning pathways.} Variability in AI practices may lead to differences in what students learn through the same instructional activities. \textit{How do different AI practices shape learning opportunities and competency development? What are the implications for instruction, assessment, and curriculum design?}

\item \textbf{Understanding collective consequences.} A recent literature review of AI harms showed how little attention has been paid to social harms relative to other harms~\cite{bernstein2025beyond}. More broadly, we know relatively little about how students are affected by the AI practices of others. \textit{How do individual AI practices give rise to collective consequences, and how are the resulting benefits and harms distributed among students?}

\item \textbf{Investigating reciprocal effects.} Prior research has examined how students' perceptions of others' AI use influence their own practices ~\cite{padiyath2024insights}. However, collective AI use can also change the environment in which these decisions are made. \textit{How do changes in educational environments influence subsequent choices and AI practices? Under what conditions do these changes reinforce or discourage specific practices?}

\item \textbf{Reconsidering AI Policies.} AI policies regulate individual behavior but may have collective consequences. \textit{How do different policies shape AI practices, and how do they mitigate, exacerbate, or redistribute their consequences?}

\item \textbf{Designing for meaningful choice.} Recent work has explored ways to help students develop and reflect on their AI practices~\cite{padiyath2024do,padiyath2026self}. Complementing these efforts, \textit{how can educators design learning environments that support students' preferred AI practices? What tensions emerge when accommodating diverse practices alongside shared learning objectives?}

\end{itemize}

In addition to this agenda, there are a few important final considerations. First, although this paper focuses primarily on the challenges introduced by collective AI use, there may also be new learning opportunities or benefit that arise from variations in collective use. A collective perspective is concerned with understanding these benefits as well as the harms focused on in this paper. Second, the reciprocal relationships described by the model do not necessarily lead to increasing AI adoption. They may also motivate students to resist AI use, limit their use, or develop new learning practices. Third, heterogeneity in AI practices is not inherently undesirable, nor should standardizing these practices necessarily be an instructional goal. Different AI practices may offer distinct pedagogical benefits. The challenge is understanding when and how these differences become problematic for students and educators.

\section{Conclusion}


Research on AI in computing education has largely focused on how individual students use AI and how those practices affect their learning. In this paper, I argue that understanding the impact of AI also requires developing an understanding of how students' individual practices collectively shape their educational environments. I introduce a model that connects individual AI practices, their individual and collective consequences, and how these consequences shape subsequent decisions about AI use.

Through this perspective, I challenge the notion that making AI optional necessarily preserves student agency. Students may be free to choose whether and how to use AI, but the viability of their choices depends partly on the choices made by others. Supporting student agency therefore requires more than helping students make informed decisions or delegating those decisions to them.

This collective perspective opens new research directions beyond agency and policy. As we continue to investigate how individual students learn with AI, we must also investigate how AI changes the environments in which students learn.

\balance

\bibliographystyle{ACM-Reference-Format}
\bibliography{sample-base}

\end{document}